# Rectangular collocation with exact Cartesian kinetic energy operator: a promising approach for nuclear few-body problems

Sergei Manzhos,[1,*] Xin-Hui Wu[2,3,4,†]

[1] School of Materials and Chemical Technology, Institute of Science Tokyo, Ookayama 2-12-1, Meguro-ku, Tokyo 152-8552, Japan

[2] Department of Physics, Fuzhou University, Fuzhou 350108, Fujian, China

[3] Dipartimento di Fisica, Università degli Studi di Milano, via Celoria 16, 20133 Milano, Italy

[4] INFN, Sezione di Milano, via Celoria 16, 20133 Milano, Italy

## Abstract

We explore the application of rectangular collocation with an exact, numerically applied, Cartesian kinetic energy operator to nuclear few-body problems. The method can be used with a variety of coordinate systems and basis functions. For the local potentials considered here, collocation avoids the evaluation of multidimensional matrix elements for basis functions such as the correlated exponentials used here for four bodies. The rectangular nature of the collocation equation facilitates systematic tuning of calculation parameters (including the numbers of basis functions and their parameters, the number of collocation points and their distribution). We consider representative three- and six-dimensional problems: triton and $^4He$ with the Malfliet–Tjon V potential. For triton, a sub-keV accuracy is achieved with 90 correlated exponential basis functions in the interparticle distances and 3,000 collocation points. For $^4He$, an accuracy on the order of 1 keV is achieved with about 1,350 center-nucleon correlated exponential basis functions in the six interparticle distances and 40,000 collocation points, or about 2 keV with about 930 functions and 20,000 points. The results suggest that the method is promising for nuclear few-body problems, as it can yield accurate energies with relatively few basis functions.

[*] E-mail: sergei.manzhos@mct.isct.ac.jp

[†] E-mail: wuxinhui@fzu.edu.cn

# 1 Introduction

Understanding how nuclear structure emerges from the interactions among nucleons is one of the central goals of nuclear physics [1,2]. Realistic nucleon–nucleon (*NN*) potentials are typically fitted to *NN* scattering data and deuteron properties [3–6]. Many nuclear-structure calculations, however, do not use such interactions directly. They rely instead on effective interactions in the shell-model valence space [7] or on nuclear energy density functionals [8], both of which are often constrained by nuclear data. Calculations that start directly from realistic interactions and solve the many-body problem essentially exactly or with controlled approximations are commonly referred to as *ab initio* nuclear calculations [2,9,10]. Comparison with experiment tests the nuclear forces if the many-body problem is solved accurately, whereas comparison of results from different many-body methods for the same Hamiltonian tests the methods themselves [11–13]. The three- and four-nucleon systems, for which essentially exact solutions are possible, are the standard testing ground for both [11,12].

*Ab initio* calculations require solving the nuclear quantum many-body problem with realistic interactions, which is difficult for two main reasons. The first is the complexity of the nuclear force. Realistic *NN* interactions [4,5,14,15] can combine strong short-range repulsion with a sizable tensor component, inducing short-range and tensor correlations between nucleons [4,16–18]. The second is the many-body problem itself. For a nucleus with $Z$ protons and $N$ neutrons ($A = Z + N$), the intrinsic wave function depends on $3A-3$ continuous coordinates ($3A-6$ for $A \geq 3$ and $L = 0$). At each spatial configuration, it can be represented by $2^A A!/(Z!\,N!)$ spin–isospin amplitudes in an uncoupled basis. The dimension of the many-body basis thus grows rapidly with the number of nucleons [1,2,19].

Considerable effort has been devoted over the past decades to developing accurate many-body methods. The Faddeev [20] and Faddeev–Yakubovsky [21] equations are exact reformulations of the three- and four-body problems, respectively, in terms of components associated with different partitions of the particles [11]. The Green’s function Monte Carlo (GFMC) method projects out the ground state from a trial wave function through stochastic imaginary-time evolution and has been applied to nuclei up to $A \approx 12$ [1,19,22]. Many other methods expand the wave function in a basis and diagonalize the Hamiltonian in that basis. Evaluating the matrix elements may require multidimensional numerical integration, depending on the basis and the interaction [17,23]. The no-core shell model (NCSM) uses harmonic-oscillator states and shell-model techniques [2]. Hyperspherical-harmonics (HH) methods expand the wave function in hyperspherical harmonics, often combined with correlation factors or effective interactions [12,24,25]. The Gaussian expansion method (GEM) expands the wave function in Gaussians whose widths form a geometric progression [23,26]. The stochastic variational method (SVM) uses explicitly correlated Gaussians selected from randomly generated candidates according to how much they lower the variational energy [27–29]. Tensor-optimized and high-momentum approaches add explicit tensor and short-range correlations to shell-model, few-body or antisymmetrized molecular dynamics (AMD) reference states, with the aim of extending such calculations to heavier nuclei [16,30–37]. Neural-network quantum states (NQS) represent the many-body wave function by an artificial neural network whose parameters are typically optimized with variational Monte Carlo [38–40]. NQS have been applied to lattice spin models [38], electronic-structure problems [41,42], and, more recently, to light nuclei and hypernuclei [43–48]. The quantum many-body problem is not unique to nuclear physics. Describing many interacting quantum particles is a central challenge in many fields of physics and chemistry, from electrons in atoms, molecules and solids to nucleons in nuclei. Methods developed in one field can therefore benefit another. Here, we apply a rectangular collocation approach originally developed for molecular vibrations to nuclear few-body problems.

Collocation [49,50] is a method to solve the Schrödinger equation by satisfying it at a number of points in configuration space. The wave functions are expanded in a basis, similar to the variational approach; but the integrals need not be computed. The number of collocation points can be larger than the basis size, leading to a rectangular matrix equation that (contrary to square collocation [51,52] or to the variational approach) is in general satisfied only approximately. This allows monitoring the residual as well as local energy at collocation points and using this information to tune basis parameters [53–58] and collocation point placement. Because integrals are not computed, a wide range of basis function types can be used, including functions that are difficult to integrate or even non-integrable functions [59,60]. Because one controls collocation point placement [61,62], singularities can be handled more readily [59,62]. By applying the exact

Cartesian-frame kinetic energy operator (KEO) numerically [63], one can use different coordinates to solve the Schrödinger equation. Basis tuning opens the possibility to solve relatively large-scale problems with relatively few basis functions. There is a conceptual overlap with variational Monte Carlo calculations using neural-network quantum states (NQS) which also effectively relies on collocation to fit the wave functions. On the other hand, the need to select appropriate coordinate and energy ranges of collocation points and their distribution, and – if one wants to fully capitalize on the advantages of rectangular collocation – basis parameters may be viewed as additional effort. However, with the widespread adoption of AI-managed workflows, this effort can be easily outsourced to AI, which is also done in this work.

While rectangular collocation with the exact Cartesian KEO has been explored for vibrational [60,63,64] and electronic [59,62] problems, it may also be advantageous for nuclear many-body problems, in particular, because it potentially allows using fewer basis functions and alleviating issues related to multidimensional integrals. In this work, we therefore explore the application of the method on prototypical few-body problems exemplified by triton and $^4He$ modeled with the (spin-independent) Malfliet–Tjon V and (spin-dependent) Malfliet–Tjon I/III potentials [65]. We consider different coordinate systems and basis functions. The results are promising: for triton, a sub-keV accuracy is achieved with 90 correlated exponential basis functions in the interparticle distances and 3,000 collocation points. For $^4He$, an accuracy on the order of 1 keV is achieved with about 1350 center-nucleon correlated exponential basis functions in the six interparticle distances and 40,000 collocation points, or about 2 keV with about 930 functions and 20,000 points. This highlights the advantage of collocation for nuclear problems: it avoids the evaluation of multidimensional matrix elements for these correlated exponentials, while other basis functions such as Gaussians resulted in worse performance.

# 2 Methods

## *2.1 Rectangular collocation with Cartesian KEO*

The Schrödinger equation in solved in chosen internal coordinates $\boldsymbol{q}$ of a few-body system. The dimensionality of $\boldsymbol{q}$ is $3N_{nuc} - 6$ where $N_{nuc}$ is the number of nucleons.

$$\hat{H}\psi(\boldsymbol{q}) = \left(\hat{T}(\boldsymbol{q}) + V(\boldsymbol{q})\right)\psi(\boldsymbol{q}) = E\psi(\boldsymbol{q}),$$

(1)

where $\hat{H}$ is the Hamiltonian operator, $\hat{T}$ is the kinetic energy operator (KEO), $V$ is the effective interaction potential, $E$ is the energy, and $\psi$ is the wavefunction, is solved by expanding the wavefunction in a basis of functions $\phi_n(\boldsymbol{q})$,

$$\psi(\boldsymbol{q}) = \sum_{n=1}^{N} c_n \phi_n(\boldsymbol{q}),$$

(2)

and satisfying the Schrödinger equation at a set of collocation points $\{\boldsymbol{q}^{(m)}\}, m = 1, \ldots, M$:

$$\sum_{n=1}^{N} c_n \left( \hat{T}\phi_n(\boldsymbol{q}^{(m)}) + V(\boldsymbol{q}^{(m)})\phi_n(\boldsymbol{q}^{(m)}) \right) = E \sum_{n=1}^{N} c_n \ \phi_n(\boldsymbol{q}^{(m)}),$$

(3)

where $\hat{T}\phi_n(\boldsymbol{q}^{(m)})$ stands for $\hat{T}\phi_n(\boldsymbol{q})\big|_{\boldsymbol{q}=\boldsymbol{q}^{(m)}}$. In matrix form,

$$\boldsymbol{A}\,\mathbf{c} = E\,\boldsymbol{B}\mathbf{c},$$

(4)

where

$$A_{mn} = \hat{T}\phi_n(\boldsymbol{q}^{(m)}) + V(\boldsymbol{q}^{(m)})\phi_n(\boldsymbol{q}^{(m)})$$

$$B_{mn} = \phi_n(\boldsymbol{q}^{(m)})$$

(5)

For a scalar wavefunction, both $\boldsymbol{A}$ and $\boldsymbol{B}$ are $M \times N$ matrices, with one row per collocation point and one column per basis function. In general, $M > N$ (rectangular collocation), and the rectangular matrix pencil (4) cannot be solved exactly [66]. The residual, which we define as

$$R = \left( \frac{\sum_{m=1}^{M} \left( \hat{H}\psi(\boldsymbol{q}^{(m)}) - E\psi(\boldsymbol{q}^{(m)}) \right)^2}{\sum_{m=1}^{M} \psi(\boldsymbol{q}^{(m)})^2} \right)^{\frac{1}{2}} = \frac{\|\boldsymbol{A}\,\boldsymbol{c} - E\,\boldsymbol{B}\mathbf{c}\,\|}{\|\boldsymbol{B}\boldsymbol{c}\|} > 0$$

(6)

therefore can provide information about the accuracy of the solution, as was used in Refs. [53,55,57,58,67,68]. Another quantity that can be used is local energy,

$$E_L(\boldsymbol{q}) = \frac{\hat{H}\psi(\boldsymbol{q})}{\psi(\boldsymbol{q})} \tag{7}$$

Its non-constancy can be used to evaluate the quality of the solution. Here we use the $|\psi|^2$-weighted standard deviation $\sigma$ of $E_{\mathrm{L}}$, which was found to be more robust [69]:

$$\sigma = \sqrt{\frac{\sum_m \omega_m \psi^2(\boldsymbol{q}^{(m)})\left(E_L(\boldsymbol{q}^{(m)}) - \overline{E}_L\right)^2}{\sum_m \omega_m \psi^2(\boldsymbol{q}^{(m)})}}, \quad \overline{E}_L = \frac{\sum_m \omega_m \psi^2\left(\boldsymbol{q}^{(m)}\right) E_L\left(\boldsymbol{q}^{(m)}\right)}{\sum_m \omega_m \psi^2(\boldsymbol{q}^{(m)})} \tag{8}$$

where $\omega_m$ is a weight which is the inverse of the density with which collocation points are sampled. It is minimized with respect to calculation parameters (including basis parameters and parameters controlling the distribution of the collocation points such as maximum potential energy $V_{\mathrm{max}}$) using the Nelder–Mead simplex method [70].

The exact KEO in Cartesian coordinates,

$$\hat{T} = -\frac{\hbar^2}{2} \sum_p \frac{\nabla_p^2}{m_p} \tag{9}$$

where $p$ indexes all nucleons (protons and neutrons) and $m_p$ is the mass of nucleon $p$, is applied numerically via central finite differences with a five-point stencil. In this way one avoids KEO transformations when changing coordinates $\boldsymbol{q}$, and it is easy to explore different $\boldsymbol{q}$. The five-point stencil with a finite-difference step size is $10^{-3}$ fm provides sufficient accuracy for the purpose of this work; for example, it converges maximum relative error of the kinetic energy vs. the analytic Laplacian of a correlated Gaussian ($\exp\left(-\sum_{ij} a_{ij} r_{ij}^2\right)$, a type of basis function used in the calculations below) to better than $10^{-9}$.

The collocation matrix equation (4) is solved by forming and solving a square generalized eigenvalue problem

$$\boldsymbol{B}^T \boldsymbol{A}\, \mathbf{c} = E\, \boldsymbol{B}^T \boldsymbol{B} \mathbf{c}, \tag{10}$$

Rather than forming $\boldsymbol{B}^T \boldsymbol{A}$ and $\boldsymbol{B}^T \boldsymbol{B} \mathbf{c}$ explicitly, which increases the condition number, we solve Eq. (10) without storing matrices of size $M \times N$: the rows of $\boldsymbol{B}$ and $\boldsymbol{A}$ are processed by blocks of $N$ equations [63]. We perform a QR factorization of $\boldsymbol{B}$, $\boldsymbol{B} = \boldsymbol{Q}\boldsymbol{F}$, where $\boldsymbol{Q}$ is of size $M \times N$ with orthonormal columns ($\boldsymbol{Q}^{\mathrm{T}} \boldsymbol{Q} = \boldsymbol{I}_N$) and $\boldsymbol{F}$ is an $N \times N$ upper-triangular matrix. Then $\boldsymbol{B}^T \boldsymbol{B} = \boldsymbol{F}^T \boldsymbol{F}$, $\boldsymbol{B}^T \boldsymbol{A} = \boldsymbol{F}^T \boldsymbol{K}$, where $\boldsymbol{K} = \boldsymbol{Q}^T \boldsymbol{A}$. Eq. (10) is then equivalent to

$$\boldsymbol{K}\boldsymbol{c} = E\boldsymbol{F}\boldsymbol{c} \tag{11}$$

$\boldsymbol{F}$ and $\boldsymbol{K}$ are first computed from the first $N$ rows of $\boldsymbol{B}$ and $\boldsymbol{A}$. Each subsequent block of $N$ rows of $\boldsymbol{B}$ is stacked below the current $\boldsymbol{F}$, and a QR factorization of the stacked $2N \times N$ matrix gives a new $\boldsymbol{F}$; the same transformation, applied to the current K stacked with $N$ rows of $\boldsymbol{A}$, updates $\boldsymbol{K}$. Eq. (11) is solved via singular value decomposition $\boldsymbol{F} = \boldsymbol{U}\boldsymbol{\Sigma}\boldsymbol{V}^T$. Singular values below $\tau\, s_{\mathrm{max}}$ (where $s_{\mathrm{max}}$ is the largest singular value of $\boldsymbol{F}$) are discarded ($\tau = 10^{-11}$ for the triton and $10^{-13}$ for $^4\mathrm{He}$) to remove near-linear dependences of the basis functions on the collocation point set. Let $\boldsymbol{\Sigma}_k$, $\boldsymbol{U}_{\boldsymbol{k}}$, and $\boldsymbol{V}_{\boldsymbol{k}}$ contain the $N_k$ singular values larger than $\tau\, s_{\mathrm{max}}$ and the corresponding columns of $\boldsymbol{U}$ and $\boldsymbol{V}$. Writing $\boldsymbol{c} = \boldsymbol{V}_k \boldsymbol{\Sigma}_k^{-1} \boldsymbol{y}$, with $\boldsymbol{y}$ a vector of $N_k$ coefficients, gives $\boldsymbol{F}\boldsymbol{c} = \boldsymbol{U}_k \boldsymbol{y}$, and projecting $\boldsymbol{K}\boldsymbol{c} = E\boldsymbol{F}\boldsymbol{c}$ onto $\boldsymbol{U}_k$ yields the standard eigenvalue problem $\boldsymbol{U}_k^T \boldsymbol{K} \boldsymbol{V}_k \boldsymbol{\Sigma}_k^{-1} \boldsymbol{y} = E\boldsymbol{y}$. $N_k$ denotes the number of kept functions reported in the results below.

## *2.2 Interaction potential and Hamiltonian*

We use the Malfliet–Tjon V interaction potential between nucleons $i$ and $j$ with inter-particle distance $r_{ij}$, which is a local, central-pair potential made of a short-range repulsive ($R$) and a longer-range attractive ($A$) Yukawa terms [65]:

$$V(r_{ij}) = \frac{V_R \exp(-\mu_R r_{ij}) - V_A \exp(-\mu_A r_{ij})}{r_{ij}} \tag{12}$$

It has no spin or isospin dependence and serves as effective interaction for the average of Malfliet and Tjon’s singlet (I) and triplet (III) potentials. The potential parameters are: $V_R = 1458.05$ MeV fm, $\mu_R = 3.11$ $fm^{-1}$, $V_A = 578.09$ MeV fm, and $\mu_A = 1.55$ $fm^{-1}$. We use $\hbar^2/m = 41.47$ MeV $fm^2$ for both neutrons and protons. The Hamiltonian is thus

$$H = -\frac{\hbar^2}{2m} \sum_{i=1}^{N_{nuc}} \nabla_i^2 + \sum_{i>j}^{N_{nuc}} V(r_{ij}) \tag{13}$$

The equal nucleon masses and otherwise similar form of the Hamiltonian make the Malfliet–Tjon V interaction potential useful to study the behavior of the rectangular collocation method with system size.

We also use the spin-dependent Malfliet–Tjon I/III potential,

$$V_{I,III}(r_{ij}) = \frac{V_R \exp(-\mu_R r_{ij}) - V_A^{I,III} \exp(-\mu_A r_{ij})}{r_{ij}} \tag{14}$$

with $V_R = 1438.72$, $V_A^{I} = 513.968$, $V_A^{III} = 626.885$ MeV fm and the same $\mu_{R,A}$ as above. These values define the benchmark model of Ref. [71]. With spin and isospin, the wavefunction at each collocation point $\boldsymbol{q}$ becomes an $n_c$-component vector and the potential an $n_c \times n_c$ matrix. The wavefunction is then a spinor

$$\Psi(\boldsymbol{q}, \boldsymbol{\sigma}, \boldsymbol{\tau}) = \sum_{\alpha=1}^{n_c} \psi_\alpha(\boldsymbol{q}) \chi_\alpha^{ST}(\boldsymbol{\sigma}, \boldsymbol{\tau}) \tag{15}$$

where $\boldsymbol{q}$ denotes the spatial coordinates. The spin and isospin projections of the $N_{nuc}$ nucleons are denoted by $\boldsymbol{\sigma} = (\sigma_1, \ldots, \sigma_{N_{nuc}})$ and $\boldsymbol{\tau} = (\tau_1, \ldots, \tau_{N_{nuc}})$, respectively. The index $\alpha$ labels the coupled spin-isospin states $|\alpha\rangle$, with $\chi_\alpha^{ST}(\boldsymbol{\sigma}, \boldsymbol{\tau}) = \langle \boldsymbol{\sigma}, \boldsymbol{\tau} | \alpha \rangle$. The spatial amplitudes $\psi_\alpha(\boldsymbol{q})$ are the components of the spinor $\psi(\boldsymbol{q})$. In the case of the triton, the total spin $S = \frac{1}{2}$ and total isospin $T = \frac{1}{2}$ are conserved. For fixed projections $M_S$ and $M_T$, the 2 spin doublets and 2 isospin doublets give $n_c = 2 \times 2 = 4$ channels. In the case of $^4He$, $S = 0$, $T = 0$ and $n_c = 4$ (2 spin singlets × 2 isospin singlets). The basis functions become products of spatial functions and spin-isospin states, antisymmetrized over all $N_{nuc}!$ permutations P of the nucleons. Each collocation point results in $n_c$ equations instead of one, one for each $\alpha$. Thus, $\boldsymbol{A}$ and $\boldsymbol{B}$ each have $n_c M$ rows indexed by $(m, \alpha)$. Combining each of $N_{\mathrm{sp}}$ spatial functions with all $n_c$ spin–isospin states gives $N = n_c N_{\mathrm{sp}}$ columns before singular value truncation.

We developed a Claude Skill with instructions for applying the method described in section 2. Claude also helped us optimize computational parameters and explore different coordinate systems and basis functions.

# 3 Results

## *3.1 Triton*

For $L = 0$ the triton wave function depends on three internal coordinates that are invariant under translation and rotation. We use the interparticle distances $r_{12}$, $r_{13}$, $r_{23}$ as internal coordinates for the basis functions. The interparticle distances are also convenient as they can be permuted to account for nucleon exchange. Because the Malfliet–Tjon V interaction is spin-independent, the ground state is a fully symmetric spatial function multiplied by the antisymmetric spin–isospin state, and symmetrization is the sum over the six permutations $P$ of the nucleons. Collocation points are generated from a four-dimensional R2 quasi-random sequence (we use “R2”, as opposed to “Rd”, even for higher-dimensional sequences to indicate the type of the sequence). The first three components sample the shape coordinates $r_{12} \in [0, \sqrt{3}\,\rho_{\mathrm{max}}]$, $|\boldsymbol{\xi}_2| \in [0, (3/2)^{1/2}\,\rho_{\mathrm{max}}]$ and $\cos\theta \in [-1, 1]$, where $\boldsymbol{\xi}_2$ is the Jacobi vector from the midpoint of nucleons 1 and 2 to nucleon 3 and $\theta$ is the angle between $\boldsymbol{\xi}_2$ and the vector from nucleon 1 to nucleon 2; the fourth component, $u_4$, is used for acceptance–rejection. A point is accepted if all $r_{\mathrm{ij}} > 0.02$ fm, the hyperradius $\rho = [(r_{12}^2 + r_{13}^2 + r_{23}^2)/3]^{1/2} \leq \rho_{\mathrm{max}} = 8$ fm, the total potential $V \leq V_{\mathrm{max}} = 10^5$ MeV, and $u_4 \leq [(V_{\mathrm{max}} - V)/(V_{\mathrm{max}} - V_{\mathrm{min}})]^{\nu} \exp(-2\kappa\rho)$, with $V_{\mathrm{min}} = -182$ MeV (approximately the minimum of $V$), $\nu = 0.25$ and $\kappa = 0.2$ $\mathrm{fm}^{-1}$. The acceptance probability and collocation point density thus decrease slowly with $V$, so that the repulsive core is covered up to $V_{\mathrm{max}}$, and exponentially with $\rho$. Because the shape coordinates are sampled uniformly while the volume element is $r_{12}^2|\boldsymbol{\xi}_2|^2\,\mathrm{d}r_{12}\,\mathrm{d}|\boldsymbol{\xi}_2|\,\mathrm{d}\cos\theta$, small distances are sampled relatively densely. The first $M$ points of the sequence are used, so that a larger point set contains all points of a smaller one. Validation points are taken from a disjoint segment of the same sequence (3,000 points starting at $n = 10^7$) with $\kappa = 0.25$ $\mathrm{fm}^{-1}$. Rows with positive $V$ are down-weighted by $\left(1 + \frac{\max[0, V(\boldsymbol{q}^{(m)})]}{V_0}\right)^{-1}$ with $V_0 = 1000$ MeV. Errors $\Delta E = E_0 - E_{\mathrm{ref}}$ are given relative to the Faddeev value $E_{\mathrm{ref}} = -8.25273$ MeV, which the stochastic variational method (SVM) reproduces ($-8.2527$ MeV) [29]. The triton has a single bound state; all higher eigenvalues lie above the breakup threshold, the two-body bound state of the Malfliet–Tjon V potential, which we compute by radial integration at $-0.41397$ MeV (a value of $-0.4107$ MeV has been reported) [29].

We compared six types of basis functions. (i) Plain Gaussians in the symmetry-adapted combinations of the distances $\chi_1 = (r_{12} + r_{13} + r_{23})/\sqrt{3}$ (breathing), $\chi_2 = (r_{12} - r_{13})/\sqrt{2}$ and $\chi_3 = (r_{12} + r_{13} - 2r_{23})/\sqrt{6}$ (shape),

$$\varphi_n = \sum_P \exp\left[-\frac{(\chi_1(Pq) - \chi_{n1})^2}{2w_{n1}^2} - \frac{(\chi_2(Pq) - \chi_{n2})^2 + (\chi_3(Pq) - \chi_{n3})^2}{2w_{n2}^2}\right], \tag{16}$$

where $Pq$ denotes the distances after the permutation $P$ of the nucleons, $\chi_{n1}$, $\chi_{n2}$ and $\chi_{n3}$ are the coordinates of the center $q_n$ of function $n$, and the widths $w_{n1} = b_1(1 + g\rho_n)$ for $\chi_1$ and $w_{n2} = b_2(1 + g\rho_n)$ for both $\chi_2$ and $\chi_3$ increase with the hyperradius $\rho_n$ of the center. The $N$ centers are the first $N$ points of a separate segment of the R2 sequence (starting at index $2 \times 10^7$) accepted with $V_{\mathrm{max}} = V_{\mathrm{c}}$, $\nu = 1$, $\kappa = 0.3$ $\mathrm{fm}^{-1}$ and $\rho_{\mathrm{max}} = 6$ fm, so that the basis parameters are $b_1$, $b_2$, $g$ and $V_{\mathrm{c}}$.

(ii) Gaussians in the logarithmic distances,

$$\varphi_n = \sum_P \exp\left[-\sum_{i<j} \frac{\left(t_{ij}(Pq) - t_{n,ij}\right)^2}{2\beta^2}\right], \quad t_{ij} = \ln\left[\frac{r_{ij} + a}{r_0}\right], \tag{17}$$

where $r_0 = 1$ fm and the centers are chosen as for (i); the parameters are $\beta$, $a$ and $V_{\mathrm{c}}$.

(iii) The Gaussians of Eq. (16) multiplied by a pair-correlation (cusp) factor,

$$\varphi_n^f = \prod_{i<j} f(r_{ij})\varphi_n, \quad f(r) = 1 - \gamma \exp\left(-\frac{r}{b_f}\right), \tag{18}$$

where $\gamma$ is fixed by the cusp condition of the Malfliet–Tjon V potential, $f'(0)/f(0) = m(V_{\mathrm{R}} - V_{\mathrm{A}})/(2\hbar^2) = 10.61$ $\mathrm{fm}^{-1}$; the parameters are $b_{\mathrm{f}}$, $b_1$, $b_2$, $g$ and $V_{\mathrm{c}}$.

(iv) Gaussians in the Eckart normal coordinates of the equilateral minimum $X_0$ of the total potential,

$$\varphi_n = \sum_P \exp\left[-\frac{(\eta_1(PX) - \eta_{n1})^2 + (\eta_2(PX) - \eta_{n2})^2}{2\lambda_E^2 \ell_E^2} - \frac{(\eta_3(PX) - \eta_{n3})^2}{2\lambda_A^2 \ell_A^2}\right] \tag{19}$$

where $X$ denotes the Cartesian coordinates of the three nucleons, $\eta_1$ and $\eta_2$ (the degenerate $E$ pair) and $\eta_3$ (the breathing mode $A_1$) are the projections of $O(X)(X - X_{\mathrm{cm}}) - X_0$ on the normal-mode vectors at $X_0$, $X_{\mathrm{cm}}$ is the center of mass, $O(X)$ is the rotation that minimizes $|O(X - X_{\mathrm{cm}}) - X_0|$ (Eckart frame) [72,73], and $\ell_{\mathrm{E}}$ and $\ell_{\mathrm{A}}$ are the harmonic-oscillator lengths of the normal modes. The centers are chosen as for (i); the parameters are $\lambda_{\mathrm{E}}$, $\lambda_{\mathrm{A}}$ and $V_{\mathrm{c}}$.

(v) Space-fixed Slater orbitals on a center nucleon,

$$\begin{gathered}
\varphi_n = \sum_P o_{alm}(x_{P2} - x_{P1}) o_{bl'm'}(x_{P3} - x_{P1}), \quad o_{alm}(v) = \exp(-\zeta_a |v|) Y_{lm}(\hat{v}) \\
n \equiv (a, l, m, b, l', m'), \quad 1 \le a, b \le n_\zeta, \quad 0 \le l, l' \le 1, \quad |m| \le l, |m'| \le l', \quad (a, l, m) \le (b, l', m')
\end{gathered} \tag{20}$$

where $x_p$ is the position of nucleon $p$ and $P1$, $P2$, $P3$ are the nucleons 1, 2, 3 after the permutation $P$, $Y_{lm}$ are real spherical harmonics, $\zeta_a$ are the $n_\zeta$ orbital exponents, and the $4n_\zeta$ orbitals are ordered by $(a, l, m)$, so that $N = 2n_\zeta(4n_\zeta + 1)$. These functions are not rotation-invariant, so the points must also sample orientations: a seven-dimensional R2 sequence gives the three shape coordinates, three components for a uniformly distributed rotation [74] and one for acceptance–rejection.

(vi) Correlated exponentials,

$$\begin{gathered}
\varphi_n = \sum_P \exp[-\zeta_a r_{P1P2} - \zeta_b r_{P1P3} - z_c r_{P2P3}] P_l(\cos\theta_{P1}) \\
n \equiv (a, b, c, l), \quad 1 \le a \le b \le n_\zeta, \quad 1 \le c \le n_z, \quad 0 \le l \le l_{\max}
\end{gathered} \tag{21}$$

where $P1$, $P2$ and $P3$ are as in Eq. (20), $P1$ being the center nucleon, $r_{P1P2}$ is the distance between nucleons $P1$ and $P2$, $\theta_{P1}$ is the angle at the center nucleon, $\cos\theta_{P1} = (r_{P1P2}{}^2 + r_{P1P3}{}^2 -$ $r_{P2P3}^2)/(2r_{P1P2}r_{P1P3})$, $\zeta_a$ and $\zeta_b$ are taken from a list of $n_\zeta$ orbital exponents, $z_c$ from a separate list of $n_z$ correlation exponents with $z_1 = 0$, and $P_l$ is the Legendre polynomial of degree $l$. A set labelled $n_\zeta \times n_z$ draws its $N$ functions from these $n_\zeta(n_\zeta + 1)n_z(l_{max} + 1)/2$ combinations. These Slater-type functions are easy to use with collocation because their multidimensional matrix elements need not be evaluated.

All basis parameters were optimized without using the reference energy. The criterion is the $|\psi|^2$-weighted standard deviation of the local energy (Eq. 8) [69] over an optimization set of 10,000 points, taken from a third segment of the R2 sequence (starting at index $3 \times 10^7$) with the density of the validation points, whereby $\omega_m = r_{12}^2|\xi_2|^2/([(V_{\mathrm{max}} - V)/(V_{\mathrm{max}} - V_{\mathrm{min}})]^\nu \exp(-2\kappa\rho))$, evaluated at $\boldsymbol{q}^{(m)}$, is the inverse of the point density, so that the sums approximate integrals over the distances. $\sigma$ vanishes for an exact eigenfunction. Solutions with a complex $E_0$, with $E_0$ above the breakup threshold or below −12 MeV, or with a second eigenvalue below the threshold are penalized. The parameters are optimized with the Nelder–Mead method [70] in logarithmic variables, and the bases (i)–(v) are grown from small sets, with $M$ increasing with $N$. For the correlated exponentials, each of the $N$ functions is one combination $(a, b, c, l)$ of Eq. (21) with $n_\zeta = 7$ orbital and $n_z = 4$ correlation exponents and $l \leq 1$; for each $N$, the combinations used and the exponents (within 0.1–20 $\mathrm{fm}^{-1}$) were optimized with $M = 3{,}000$. The space-fixed Slater orbitals are grown from three to six exponents, one exponent at a time with all exponents re-optimized at each step ($M = 33N$). For the Gaussian bases (i)–(iv), $N$ is doubled from 25 to 1,600 with $M = 6N$ ($12N$ for (ii)), and all parameters are re-optimized at each $N$, starting at $N = 25$ from $b_1 = b_2 = 0.4$ fm, $g = 0.2$ $\mathrm{fm}^{-1}$, $V_{\mathrm{c}} = 300$ MeV, $\beta = 0.5$, $a = 0.5$ fm, $b_{\mathrm{f}} = 0.9$ fm, $\lambda_{\mathrm{E}} = 1.0$ and $\lambda_{\mathrm{A}} = 1.3$, and at larger $N$ from the optimum at the previous $N$. $E_0$ is computed with the $M$ collocation points; $\sigma$, $R$ and the number of kept functions are evaluated on the validation points (for (v), 2,000 points of the seven-dimensional sequence).

**Table 1** compares the results obtained with different types of basis functions for representative basis set sizes and collocation point numbers.

**Table 1**. Triton ground-state energy (Malfliet–Tjon V) for different types of basis functions; $N$ is the number of basis functions and $M$ the number of collocation points. Basis parameters are those of Eqs. (16)-(21), optimized as described in the text. For the four Gaussian bases (i)–(iv), $M$ collocation points were used in the optimization. The values of $E_0$ and $\Delta E$ on the upper and lower lines correspond to $M$ and $2M$ points, respectively. $\Delta E$ is relative to $E_{\mathrm{ref}} = -8.25273$ MeV [29]. For correlated exponentials, the label “$n_\zeta \times n_z$, $l \le l_{\mathrm{max}}$” means that $\zeta_a$ and $\zeta_b$ in Eq. (21) are taken, as unordered pairs, from $n_\zeta$ orbital exponents (giving $n_\zeta(n_\zeta + 1)/2$ combinations), $z_c$ from $n_z$ correlation exponents on the distance $r_{P2P3}$ between the other two nucleons (always including 0), and $l_{\mathrm{max}}$ is the highest degree of the Legendre polynomial in the angle $\theta_{P1}$ at the center nucleon $P1$. In the last row, combining 90 spatial basis functions with four spin–isospin states gives $N = 4 \times 90 = 360$.

| Basis | Parameters | $N$ | $M$ | $E_0$ (MeV) | $\Delta E$ (keV) |
| --- | --- | --- | --- | --- | --- |
| Plain Gaussians | $b_1 = 0.43$ fm, $b_2 = 0.50$ fm, $g = 0.27$ $fm^{-1}$, $V_c = 316$ MeV | 800 | 4800<br>9600 | −8.2129<br>−8.2241 | +39.8<br>+28.7 |
| Plain Gaussians | $b_1 = 0.47$ fm, $b_2 = 0.47$ fm, $g = 0.27$ $fm^{-1}$, $V_c = 343$ MeV | 1600 | 9600<br>19 200 | −8.2450<br>−8.2360 | +7.7<br>+16.8 |
| Gaussians in $\ln(r + a)$ | $\beta = 0.60$, $a = 0.46$ fm, $V_c = 365$ MeV | 800 | 9600<br>19 200 | −8.2436<br>−8.2442 | +9.1<br>+8.5 |
| Gaussians in $\ln(r + a)$ | $\beta = 0.61$, $a = 0.46$ fm, $V_c = 371$ MeV | 1600 | 19 200<br>38 400 | −8.2463<br>−8.2445 | +6.4<br>+8.2 |
| Cusp factor × Gaussians | $b_f = 0.31$ fm, $b_1 = 0.51$ fm, $b_2 = 0.50$ fm, $g = 0.23$ $fm^{-1}$, $V_c = 586$ MeV | 800 | 4800<br>9600 | −8.2323<br>−8.2453 | +20.5<br>+7.5 |
| Cusp factor × Gaussians | $b_f = 0.28$ fm, $b_1 = 0.45$ fm, $b_2 = 0.45$ fm, $g = 0.23$ $fm^{-1}$, $V_c = 740$ MeV | 1600 | 9600<br>19 200 | −8.2292<br>−8.2305 | +23.6<br>+22.3 |
| Gaussians in Eckart normal coordinates | $\lambda_E = 1.09$, $\lambda_A = 1.56$, $V_c = 404$ MeV | 800 | 4800<br>9600 | −8.2165<br>−8.2344 | +36.3<br>+18.3 |
| Gaussians in Eckart normal coordinates | $\lambda_E = 1.04$, $\lambda_A = 1.60$, $V_c = 427$ MeV | 1600 | 9600<br>19 200 | −8.3129<br>−8.2294 | −60.2<br>+23.3 |
| Space-fixed Slater × $Y_{lm}$ | $l \le 1$, $n_\zeta = 6$; exponents $\zeta_a$ = 0.595, 0.948, 1.747, 4.304, 4.442, 4.566 $fm^{-1}$ | 300 | 9900 | −8.2436 | +9.2 |
| Correlated exponentials | $7 \times 4$, $l \le 1$; exponents: $\zeta_a$ = 0.312, 0.544, 0.836, 1.132, 1.593, 2.575, 4.349 and $z_c$ = 0, 0.870, 4.505, 7.058 $fm^{-1}$ | 90 | 3000 | −8.25265 | +0.08 |
| Correlated exponentials, spin–isospin | $7 \times 4$, $l \le 1$; exponents: $\zeta_a$ = 0.312, 0.544, 0.836, 1.132, 1.593, 2.575, 4.349 and $z_c$ = 0, 0.870, 4.505, 7.058 $fm^{-1}$ | 360 | 3000 | −8.25265 | +0.08 |

The correlated exponentials perform best: the $7 \times 4$, $l \leq 1$ set of 90 functions is within 0.1 keV of the reference with 3,000 and 6,000 collocation points. The Gaussian bases (i)–(iv), grown to $N = 1{,}600$, do not reach this accuracy. Plain Gaussians remain 8–17 keV above the reference and Gaussians with a cusp factor 22–24 keV, with $\sigma$ above 2 MeV for both. Gaussians in logarithmic distances reach the lowest $\sigma$ of the Gaussian bases (0.05 MeV), but from $N = 400$ the singular value truncation keeps fewer than 150 of their functions, and the energy stays 6–8 keV above the reference. The Eckart construction is exactly invariant but not differentiable at collinear geometries, where the optimal rotation is degenerate; there the finite-difference kinetic energy has no plateau in the step size, $\sigma$ stays near 30 MeV, and the energy changes by up to 83 keV between $M$ and $2M$. The space-fixed Slater functions require sampling of orientations; with six exponents, the relative L2 norm of the wave function changes by 0.14 % when the point set is rotated, and $\sigma$ remains 2.2 MeV although the energy is within 9.2 keV of the reference. Within the correlated exponentials the exponent $z_c$ is essential (without it the errors are 0.1–5 MeV), and several orbital exponents are needed because the wave function combines the repulsive core ($\approx 0.3$ fm), the range of the attraction ($\approx 0.65$ fm) and a size of several fm; polynomial forms with a single exponent (Hylleraas type) failed by several MeV.

The spinor formulation with explicit spin and isospin gives the same energies as the spatially symmetric reduction, as expected for a spin-independent interaction.

Convergence with the basis is shown in **Table 2** and **Figure 1**a. With $M = 3{,}000$, the sets deviate from the reference by +33.4, +2.6, −5.7 and −2.7 keV with $N = 50$, 60, 70 and 80, and by +0.08, +0.16 and +0.09 keV with $N = 90$, 100 and 120. The criterion $\sigma$ decreases monotonically from 0.87 MeV for $N = 50$ to 0.061 MeV for $N = 120$, as does the residual $R$, whereas the energy is not monotone in $N$, as is expected with collocation. All functions are kept by the singular value truncation.

**Table 2.** Convergence of the correlated-exponential basis with $N$ (triton, Malfliet–Tjon V): $n_\zeta = 7$ orbital and $n_z = 4$ correlation exponents, $l \leq 1$, combinations and exponents optimized for each $N$ (see text), $M = 3{,}000$. "Kept" is the number of basis functions retained by the singular value truncation; $R$ is the residual of Eq. (6) and $\sigma$ the $|\psi|^2$-weighted standard deviation of $E_L$ (Eq. 8), both on the validation set.

| Exponent set | Parameters ($fm^{-1}$) | $N$ | Kept | $E_0$ (MeV) | $\Delta E$ (keV) | $R$ (MeV) | $\sigma$ (MeV) |
|---|---|---|---|---|---|---|---|
| $7 \times 4, l \leq 1$ | $\zeta_a$ = 0.436, 0.540, 0.854, 1.051, 1.520, 2.706, 4.441<br>$z_c$ = 0, 0.906, 4.639, 6.977 | 50 | 50 | −8.21929 | +33.44 | 0.858 | 0.874 |
| $7 \times 4, l \leq 1$ | $\zeta_a$ = 0.390, 0.565, 0.863, 1.158, 1.571, 2.417, 4.485<br>$z_c$ = 0, 1.034, 4.595, 6.788 | 60 | 60 | −8.25013 | +2.60 | 0.458 | 0.555 |
| $7 \times 4, l \leq 1$ | $\zeta_a$ = 0.364, 0.527, 0.844, 1.238, 1.395, 2.364, 4.382<br>$z_c$ = 0, 0.867, 4.652, 6.959 | 70 | 70 | −8.25838 | −5.65 | 0.250 | 0.183 |
| $7 \times 4, l \leq 1$ | $\zeta_a$ = 0.319, 0.520, 0.798, 1.223, 1.458, 2.539, 4.143<br>$z_c$ = 0, 0.865, 4.581, 6.653 | 80 | 80 | −8.25545 | −2.72 | 0.189 | 0.153 |
| $7 \times 4, l \leq 1$ | $\zeta_a$ = 0.312, 0.544, 0.836, 1.132, 1.593, 2.575, 4.349<br>$z_c$ = 0, 0.870, 4.505, 7.058 | 90 | 90 | −8.25265 | +0.08 | 0.144 | 0.071 |
| $7 \times 4, l \leq 1$ | $\zeta_a$ = 0.388, 0.545, 0.815, 1.162, 1.506, 2.446, 4.451<br>$z_c$ = 0, 0.895, 4.554, 7.321 | 100 | 100 | −8.25257 | +0.16 | 0.061 | 0.062 |
| $7 \times 4, l \leq 1$ | $\zeta_a$ = 0.403, 0.559, 0.841, 1.235, 1.526, 2.394, 4.474<br>$z_c$ = 0, 0.963, 4.660, 6.943 | 120 | 120 | −8.25264 | +0.09 | 0.030 | 0.061 |

**Figure 1**b shows the dependence on the number of collocation points for $N = 90$. From $M =$ 3,000 to 24,000 ($M/N \approx 33–270$) the energy varies by 0.19 keV and stays within 0.11 keV of the reference; with $M = 1500$ ($M/N \approx 17$) it is 0.42 keV below the reference. With fewer points the energy approaches the reference from above: +3.87, +1.80 and +0.14 keV with $M = 300$, 400 and 500 ($M/N \approx 3–6$), and −0.41 keV with $M = 1,000$. The small deviation at $M = 500$ is fortuitous: $\sigma$ is 1.07 MeV there, compared with 0.15 MeV at $M = 1,000$ and 0.07 MeV at $M = 3,000$. The point region must include the repulsive core (**Figure 1**c): with $V_{max} = 300$, $10^3$ and $3 \times 10^3$ MeV the energy is 142, 21 and 1.8 keV above the reference, and for $V_{max} \geq 10^4$ MeV it is converged to 0.04 keV.

How does collocation compare to other methods in terms of computational expense? The reference value was itself obtained using multiple square 2D collocation calculations [75]. The configuration-space Faddeev equations were solved by expanding the amplitude in each partial-wave channel in bicubic splines in the hyperradius and the hyperangle and satisfying the equations at four collocation points per interval, i.e., by square collocation on several two-dimensional grids, with the energy extrapolated in the grid size. With the same spline collocation, Friar, Gibson and Payne [76] needed four partial-wave channels (pair orbital angular momenta up to 6), each on a $\rho \times \theta$ grid, to converge the Malfliet–Tjon V triton energy to about 1 keV. The stochastic variational method reproduces the Faddeev value with 80 explicitly correlated Gaussians, each with *individually* optimized nonlinear parameters [29]. The rectangular collocation used here needs no partial-wave expansion or dimensional sub-grids; the basis functions depend on all three interparticle distances, the collocation points sample the full three-dimensional internal space, and the $7 \times 4$, $l \leq 1$ correlated-exponential basis ($N = 90$, with 10 optimized exponents *in total*, not individually) is within 0.1 keV of the Faddeev value with $M = 3,000$ points.

Expansions in hyperspherical harmonics or oscillator functions converge more slowly for the Malfliet–Tjon V triton because of the repulsive core, and their efficiency depends on building the short-range correlation into the basis. Ref. [77] obtained a value −8.240 MeV, 13 keV above the Faddeev value, from a single product of numerically determined pair functions, and −8.250 MeV, 3 keV above, after multiplying this product by the 41 symmetric $L = 0$ harmonic-oscillator states with up to 16 oscillator quanta. With an effective interaction in the hyperspherical-harmonics basis, Ref. [78] obtained −8.244(8) MeV. The correlated exponentials, which contain no precomputed correlation function, deviate from the Faddeev value by 2.6 keV with $N = 60$ and by 0.1 keV with $N = 90$ functions (all functions kept).

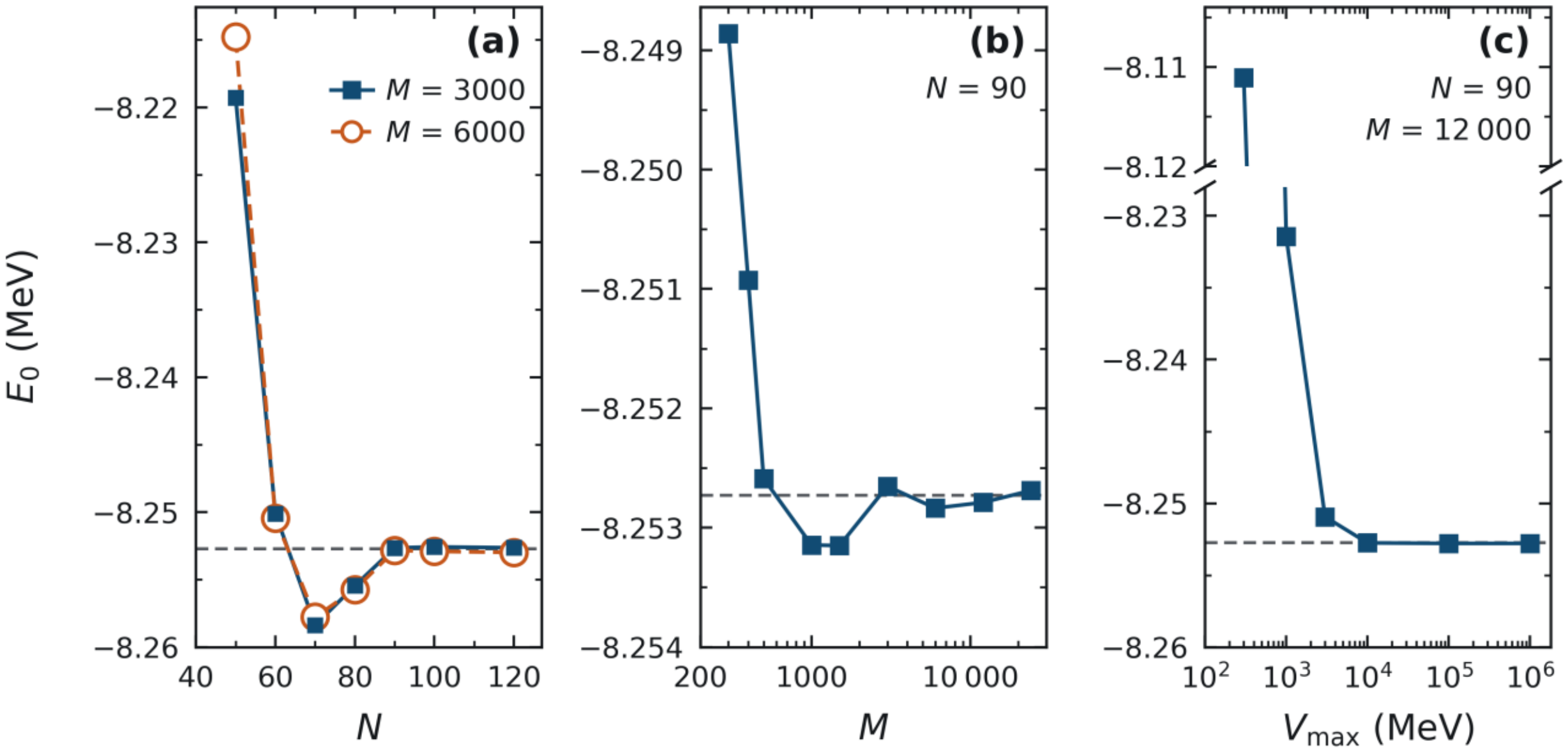

**Figure 1.** Convergence of the triton ground-state energy (Malfliet–Tjon V) with correlated exponentials: (a) with the number of basis functions $N$ = 50–120 ($M$ = 3,000 and 6,000), (b) with the number of collocation points $M$ = 300–24,000 ($N$ = 90), and (c) with the upper limit $V_{max}$ of the potential in the point region ($N$ = 90, $M$ = 12,000; broken energy axis). Horizontal dashed lines: reference energy. [29]

### *3.2 $^4He$*

We now apply rectangular collocation to the Malfliet–Tjon V model of $^4$He, a six-dimensional problem, using the type of basis functions found to be most effective in the triton example, i.e. correlated exponentials. For $L = 0$, the $^4$He wave function depends on six internal coordinates, here taken to be the six interparticle distances $r_{ij}$. As for the triton, the ground state with the Malfliet–Tjon V interaction is a fully symmetric spatial function multiplied by the antisymmetric spin–isospin state, and symmetrization is the sum over the 24 permutations $P$ of the four nucleons. We use the four-body extension of the correlated exponentials of Eq. (21) on a center nucleon,

$$\varphi_n = \sum_P \exp\left(-\zeta_a r_{P_1P_2} - \zeta_b r_{P_1P_3} - \zeta_d r_{P_1P_4} - z_c\left(r_{P_2P_3} + r_{P_2P_4} + r_{P_3P_4}\right)\right) g_k$$

$$n \equiv (a, b, d, c, k), 1 \leq a \leq b \leq d \leq n_\zeta, 1 \leq c \leq n_z, 0 \leq k \leq 3, \zeta_a + \zeta_b + \zeta_d + 3z_c \leq \Lambda \tag{22}$$

where $P1, \ldots, P4$ are the nucleons after the permutation $P$, $P1$ being the center nucleon, $g_0 = 1$ and $g_1$, $g_2$, $g_3$ are the cosines of the angles at the center nucleon between the directions to $P2$ and $P3$, to $P2$ and $P4$, and to $P3$ and $P4$, $\zeta_a$, $\zeta_b$ and $\zeta_d$ are taken from a list of $n_\zeta$ orbital exponents, and $z_c$ from a list of $n_z$ correlation exponents with $z_1 = 0$. A set labelled $n_\zeta \times n_z$ contains all combinations of Eq. (22) whose total decay rate $\zeta_a + \zeta_b + \zeta_d + 3z_c$ does not exceed $\Lambda = 12$ $fm^{-1}$; steeper functions are significant at only a few (1–8 points) of several thousand collocation points and are not determined by them. $N$ therefore depends on the exponents; for $7 \times 5$ it is 1348 instead of $4n_z n_\zeta(n_\zeta + 1)(n_\zeta + 2)/6 = 1680$.

Collocation points are generated with a similar procedure as for the triton, from a seven-dimensional R2 sequence. The first six components sample the Jacobi lengths $|\xi_1| = r_{12} \in [0, \sqrt{2}\, \rho_{\text{max}}]$, $|\xi_2| \in [0, (3/2)^{1/2}\, \rho_{\text{max}}]$ and $|\xi_3| \in [0, (4/3)^{1/2}\, \rho_{\text{max}}]$, where $\xi_3$ is the vector from the center of mass of nucleons 1–3 to nucleon 4, the cosines of the angles of $\xi_2$ and $\xi_3$ with $\xi_1$ in $[-1, 1]$ and the azimuth of $\xi_3$ in $[0, 2\pi)$; the seventh component is used for acceptance–rejection as for the triton, with $V_{\text{min}} = -400$ MeV, $\nu = 0.25$, $\kappa = 0.3$ $fm^{-1}$ and $\rho = (\Sigma_{i<j} r_{ij}^2/4)^{1/2} \leq \rho_{\text{max}}$. These ranges contain all 24 labellings of each configuration rather than a symmetry-unique zone. We also tested R2 points restricted to a symmetry-unique zone ($r_{12}$ the shortest distance and $r_{13}$ the shortest of $r_{13}$, $r_{14}$, $r_{23}$ and $r_{24}$). With the same acceptance, the points move to shorter pair distances, and the energy rises by 2–8 keV; with the point density matched to that of the full sampling by an additional acceptance factor, the accuracy is the same as with the full sampling, but at a higher cost of generating the points. Rows are weighted as for the triton, i.e. Rows with positive $V$ are down-weighted by $\left(1 + \frac{\max[0, V(\boldsymbol{q}^{(m)})]}{V_0}\right)^{-1}$ with $V_0 = 1{,}000$ MeV. Validation points (10,000, starting at $n = 10^7$-th element of the R2 sequence) and optimization points (10,000, starting at $n = 3 \times 10^7$) are generated with the same $\rho_{\text{max}}$ as the collocation points and $V_{\text{max}} = 10^4$ MeV (see below). The singular value threshold is $\tau = 10^{-13}$. Errors $\Delta E = E_0 - E_{\text{ref}}$ are given relative to $E_{\text{ref}} = -31.36$ MeV, the Faddeev–Yakubovsky value [29,79], which the SVM reproduces (−31.360 MeV) [29]; the coupled-rearrangement-channel Gaussian (CRCG) [80] method gives −31.357 MeV [29,81]. As both methods are variational, we assume that the exact energy of this Hamiltonian is at or below −31.360 MeV.

The exponents were optimized with a somewhat modified criterion due to the higher dimensionality, and consequently, lower collocation point density in the configuration space. For

$^4$He, the σ of Eq. (8) is dominated by a few points: with 10,000 points and $V_{\mathrm{max}} = 10^4$ MeV, five points are responsible for about 65% of $\sigma^2$. They lie at pair distances of 0.07–0.15 fm, where $E_{\mathrm{L}}$ reaches $10^2$–$10^4$ MeV, and in the outer region ($\rho$ = 7–10 fm), where $|\psi|$ is about $10^{-5}$ of its maximum. This makes $\sigma$ on a finite collocation point set less reliable, for example, $\sigma$ of the same wave function differed by 11% on average (up to 45%) between two independent point sets and by 18% (up to a factor of 2) between the singular value thresholds $3 \times 10^{-13}$, $10^{-13}$ and $10^{-14}$; with $V_{\mathrm{max}} = 10^5$ MeV and 3000 points, which reach pair distances of 0.02 fm, two point sets differ by a factor of 2 on average and up to 10. We therefore use a winsorized $\sigma$ [82],

$$\sigma_w = \sqrt{\frac{\sum_m \omega_m \psi^2(q_m)\left(d_m - \overline{d}\right)^2}{\sum_m \omega_m \psi^2(q_m)}}$$

$$d_m = \min\{\max[E_{\mathrm{L}}(q_m) - \tilde{E}_{\mathrm{L}}, -ts], ts\} \tag{23}$$

where $\tilde{E}_{\mathrm{L}}$ and $s$ are the $|\psi|^2$-weighted medians of $E_{\mathrm{L}}$ and of $|E_{\mathrm{L}} - \tilde{E}_{\mathrm{L}}|$, $t = 10$, and $\bar{d}$ is the weighted mean of $d_m$, with the weights of Eq. (8). Deviations larger than $ts$ are capped rather than removed, so that $\sigma_{\mathrm{w}}$ remains continuous in the basis parameters and badly described regions still contribute; the cap affects 2–3% of the $|\psi|^2$ weight. $\sigma_{\mathrm{w}}$ differs by 4.5% between the two point sets and by 2.7% between the thresholds, and it decreases monotonically with $N$ (**Table 3**).

The exponents were optimized by coordinate descent [83] (each exponent in turn multiplied by 0.95 and 1.05, then by 0.99 and 1.01, until no step lowers the criterion) with $\sigma_{\mathrm{w}}$ on the optimization points, $\rho_{\mathrm{max}} = 10$ fm, $V_{\mathrm{max}} = 10^4$ MeV for all points and $M \approx 12N$ (5,000, 9,000, 11,000, 13,000 and 17,000 for the five sets of **Table 3**), starting from the results of preliminary optimizations. Solutions with a complex $E_0$, with $E_0$ above the $^3$H + p threshold or below −40 MeV, or with a second eigenvalue more than 0.05 MeV below the threshold are penalized; the threshold, −8.2529 MeV, is the triton energy computed above. The energies reported below are computed at $\rho_{\mathrm{max}}$ = 10, 12 and 14 fm with collocation points up to $V_{\mathrm{max}} = 10^5$ MeV, which include the shortest pair distances (**Figure 2**c); $\sigma_{\mathrm{w}}$ is always evaluated on the validation points with $V_{\mathrm{max}} = 10^4$ MeV.

**Table 3** and **Figure 2**a show the convergence with the basis. $\sigma_w$ on the validation points decreases monotonically from 1.27 MeV for $5 \times 4$ ($N = 440$) to 0.15 MeV for $7 \times 5$ ($N = 1348$). With $M = 40{,}000$, the energy is 59 keV above the reference with $N = 440$ and 4 keV with $N = 756$, and from $N = 932$ it is within 1.3 keV of the reference (+0.8, +1.3 and +0.3 keV for $6 \times 5$, $7 \times 4$ and $7 \times 5$, averaged over $\rho_{\text{max}} = 10$, 12 and 14 fm). The variation with $\rho_{\text{max}}$, 1–3 keV for the larger sets, reflects the dependence on the point set: the three $\rho_{\text{max}}$ use different points, and points restricted to the symmetry-unique zone with matched density show a similar scatter. The singular value truncation keeps 78–82% of the functions; with $\tau = 10^{-14}$ the energies change by less than 0.2 keV, except for $7 \times 4$ (1.8 keV).

**Table 3**. Convergence of the center-nucleon correlated-exponential basis with $N$ ($^4He$, Malfliet–Tjon V): sets $n_\zeta \times n_z$ of Eq. (22) with $\Lambda = 12$ $fm^{-1}$, exponents optimized using $\sigma_w$ (Eq. 23) for each set (see text). $E_0$ and $\Delta E$ are means over $\rho_{\text{max}} = 10$, 12 and 14 fm ($\Delta E$ with the half-range), with collocation points up to $V_{\text{max}} = 10^5$ MeV and $\tau = 10^{-13}$; $E_0$, "Kept" and $\sigma_w$ (validation points, $V_{\text{max}} = 10^4$ MeV, mean over $\rho_{\text{max}}$) refer to $M = 40\,000$. $\Delta E$ is relative to $E_{\text{ref}} = -31.36$ MeV. [29,79]

| Exponent set | Parameters ($fm^{-1}$) | $N$ | Kept | $E_0$ (MeV) | $\Delta E$ (keV) | | $\sigma_w$ (MeV) |
| --- | --- | --- | --- | --- | --- | --- | --- |
| | | | | | $M = 20\,000$ | $M = 40\,000$ | |
| $5 \times 4$ | $\zeta_a$ = 0.543, 0.664, 1.773, 2.555, 4.416<br>$z_c$ = 0, 0.573, 0.823, 2.501 | 440 | 348 | −31.30078 | +63.2 ± 4.6 | +59.2 ± 9.6 | 1.269 |
| $6 \times 4$ | $\zeta_a$ = 0.363, 0.506, 1.361, 2.036, 3.150, 4.937<br>$z_c$ = 0, 0.448, 0.802, 1.721 | 756 | 620 | −31.35597 | +4.0 ± 2.1 | +4.0 ± 5.2 | 0.425 |
| $6 \times 5$ | $\zeta_a$ = 0.381, 0.555, 1.043, 2.195, 3.207, 4.871<br>$z_c$ = 0, 0.452, 0.857, 1.128, 1.616 | 932 | 765 | −31.35918 | +2.1 ± 1.4 | +0.8 ± 3.2 | 0.264 |
| $7 \times 4$ | $\zeta_a$ = 0.410, 0.528, 1.196, 1.324, 2.924, 3.742, 4.562<br>$z_c$ = 0, 0.430, 0.818, 2.172 | 1060 | 857 | −31.35872 | +1.6 ± 3.1 | +1.3 ± 2.0 | 0.249 |
| $7 \times 5$ | $\zeta_a$ = 0.314, 0.560, 0.902, 1.363, 2.895, 3.110, 4.863<br>$z_c$ = 0, 0.422, 0.896, 1.213, 2.084 | 1348 | 1053 | −31.35969 | +0.8 ± 2.3 | +0.3 ± 1.2 | 0.154 |

**Figure 2**b shows the dependence on the number of collocation points for $N = 1348$. From $M = 10,000$ ($M/N \approx 7$) the energy is within 3 keV of the reference, and with $M = 40,000$ and 80,000 it deviates by $+0.3 \pm 1.2$ and $-0.2 \pm 0.7$ keV (mean and half-range over $\rho_{max}$). Unlike for the triton, $M/N \approx 2–4$ is not sufficient if one desires a keV accuracy: the energy is then 20 and 7 keV below the reference, with a spread of up to 24 keV across point sets. The repulsive core matters more than for the triton (**Figure 2**c): with collocation points up to $V_{max} = 10^3$, $3 \times 10^3$, $10^4$, $3 \times 10^4$ and $10^5$ MeV the energy is 51, 14, 2.9, 0.6 and 0.3 keV above the reference; with 300 MeV it is about 120 keV above the reference for $\rho_{max} = 12$ and 14 fm, and a spurious eigenvalue appears for $\rho_{max} = 10$ fm. The two values of $V_{max}$ therefore serve different purposes: the collocation points need $10^5$ MeV, whereas $\sigma_w$ is computed with $10^4$ MeV, where no single point dominates it. The exponents are insensitive to this choice: a $7 \times 5$ set optimized with a different criterion ($\sigma$ restricted to $r_{ij} \geq 0.2$ fm) and $V_{max} = 10^5$ MeV gives the same energy to 0.01 keV with the same points. With collocation points up to $10^5$ MeV, $\sigma_w$ is 10–20% higher than with $10^4$ MeV, because the fit gives more weight to the shortest distances. $\rho_{max} = 10$ fm is sufficient: the energies at 10, 12 and 14 fm differ by no more than the point-set scatter, whereas with $\rho_{max} = 6$ fm an earlier basis was 62 keV below the reference.

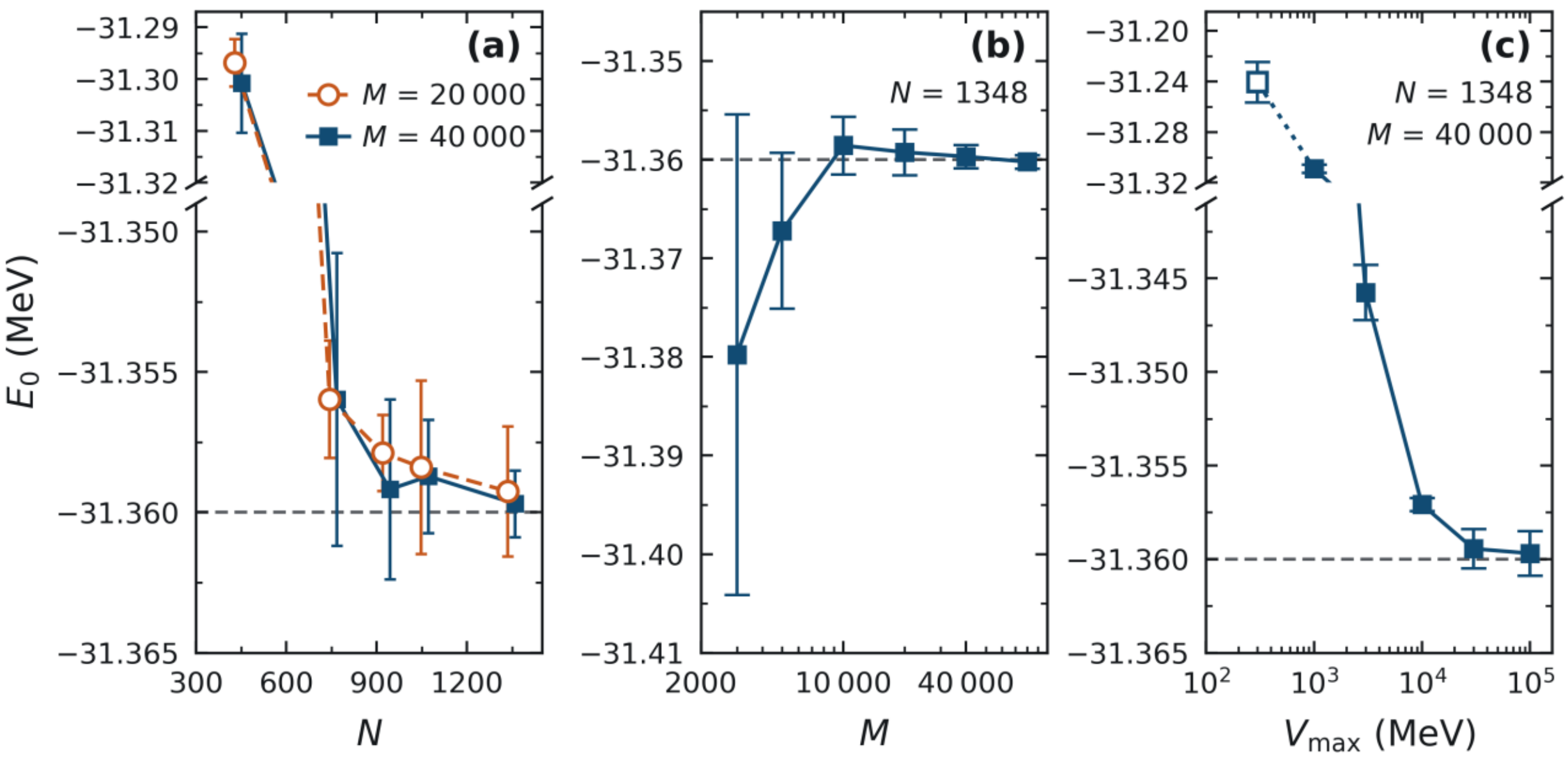

**Figure 2**. Convergence of the $^4He$ ground-state energy (Malfliet–Tjon V) with center-nucleon correlated exponentials (Eq. 22, exponents optimized on $\sigma_w$, collocation points up to $V_{max} = 10^5$ MeV unless stated): (a) with the number of basis functions $N = 440–1348$ (sets of Table 3, $M = 20,000$ and 40,000), (b) with the number of collocation points $M = 3,000–80,000$ ($7 \times 5$, $N = 1348$), and (c) with the upper limit $V_{max}$ of the potential in the region of the collocation points ($7 \times 5$, $M = 40,000$; open symbol at 300 MeV: mean of $\rho_{max} = 12$ and 14 fm only, see text). Symbols: means over $\rho_{max} = 10$, 12 and 14 fm; error bars: half-range; broken energy axes in (a) and (c). Horizontal dashed lines: reference energy [29].

In total, 11 exponents (7 orbital and 4 correlation exponents) define the 1348 functions of the $7 \times 5$ basis, which reproduces the Faddeev–Yakubovsky and SVM values within 1 keV with $M$ = 40,000–80,000 collocation points, without partial-wave expansion and without computing integrals; the SVM uses explicitly correlated Gaussians with individually optimized nonlinear parameters [29]. Compared with the triton, where 90 functions and 3,000 points gave 0.1 keV, about 15 times more functions and 10–30 times more points are needed for 1 keV in the six-dimensional space of $^4He$.

As for the triton, the spinor formulation of Eq. (15) was applied to $^4He$ with the $7 \times 5$ basis ($4N_{sp} = 5,392$ basis functions including spin and isospin) and the same $M = 40,000$ collocation points. With the Malfliet–Tjon V potential, it gives $E_0 = -31.3597 \pm 0.0011$ MeV (mean and half-range over $\rho_{max}$ = 10, 12 and 14 fm), within 0.06 keV of the spatially symmetric reduction at each $\rho_{max}$, and the ground state is fully spatially symmetric, as expected for a spin-independent interaction.

With the Malfliet–Tjon I/III potential of Eq. (14), the energy depends on the pair states in which $V_I$ and $V_{III}$ act. With $V_I$ in the spin-singlet, isospin-triplet and $V_{III}$ in the spin-triplet, isospin-singlet pair states, i.e., in all even pair partial waves, and no interaction in the odd ones, $E_0 = -31.545 \pm 0.002$ MeV, and the spatial wave function contains a 0.7% admixture of mixed symmetry ([2,2] of the permutation group of four nucleons). With $V_I$ and $V_{III}$ acting in all spin-singlet and spin-triplet pair states, respectively, i.e., also in the odd waves, $E_0 = -32.069 \pm 0.002$ MeV (1.6% mixed symmetry). For the triton, the corresponding spinor calculations ($7 \times 4$, $l \leq 1$, all 224 combinations of Eq. (21), $M = 6,000$) give −8.731 and −8.882 MeV. Setting $V_I = V_{III} = V$ of Eq. (12) reproduces the Malfliet–Tjon V energy of $^4He$ to 0.01 keV, and the original parameters of the potential [65,84] change the energies by less than 22 keV. In the benchmark model, the potential acts only in the $^1S_0$ and $^3S_1$ pair states [71]. To isolate the effect of the pair partial waves beyond S, we restricted the potential to S waves by replacing, in the potential term of each collocation equation, the basis functions by their averages over the direction of $\mathbf{r}_{ij}$ with all other relative vectors fixed, evaluated by quadrature (8 Gauss–Legendre nodes in $\cos \theta \times 16$ azimuths for $^4He$ and 24 nodes for the triton; the energies change by less than 0.3 keV relative to $6 \times 12$ and 12 nodes). With the same bases and collocation points, this gives $E_0 = -30.332 \pm 0.002$ MeV for $^4He$ and −8.537 MeV for the triton. With the same MT-I/III parameters as in Eq. (14) and the interaction restricted to the $^1S_0$ and $^3S_1$ pair states, Ciesielski and Carbonell obtained −30.324 MeV for $^4He$ using the Faddeev–Yakubovsky equations with $l_y$, $l_z \leq 2$ [85]. Papp and Plessas obtained −8.5358 MeV for the triton using the Faddeev equations [86]. Our *S*-wave results are lower by approximately 8 and 1 keV, respectively.

# 4 Conclusions

We applied the rectangular collocation approach with numerical evaluation of the Cartesian KEO to representative nuclear few-body problems exemplified by the triton and $^4He$ modeled with the Malfliet–Tjon V potential. The nuclear Schrödinger equation was solved in three and six internal coordinates, respectively. Rectangular collocation allowed us to test different types of basis functions and coordinate systems. Correlated exponential basis functions worked best among the six types tested for the triton, achieving sub-keV accuracy with 90 basis functions in the interparticle distances and 3,000 collocation points. For 4He, an accuracy on the order of 1 keV was achieved with about 1,350 center-nucleon correlated exponential basis functions in the six interparticle distances and 40,000 collocation points. An accuracy of about 2 keV was achieved with about 930 functions and 20,000 points. In addition, we demonstrated that the method can be used also considering spin-isospin degrees of freedom.

The calculations presented in this work are an important test for rectangular collocation, as there are certain differences between the nuclear problems and the vibrational and electronic problems on which rectangular collocation was used before. Contrary to the electronic Schrödinger equation solved in ab initio computational chemistry and similar to the vibrational problem, a nucleus is self-bound, and one solves the Schrödinger equation in internal coordinates [87]. However, with interatomic potentials, no pair of atoms comes close within the region that needs to be sampled with collocation points, so bond coordinates or normal mode coordinates are natural. In the nuclear few-body problems considered here, all pairs have the same repulsive core, and the bond coordinates treat some pairs explicitly and some only through the angles, making them less efficient. For the Malfliet–Tjon V potential, the nuclear wave function penetrates deep into the core. In our triton calculations, the four Gaussian bases gave larger deviations from the reference energy than the correlated exponentials (**Table 1**). Near the coincidence of two nucleons, the 1/r behavior of the potential gives the wave function a Kato cusp, and at large distances it decays exponentially. Exponential functions of the interparticle distances can capture this behavior directly, whereas Gaussian expansions may require more terms to approximate it, as in electronic-structure calculations with Gaussian basis sets.

One potential drawback of collocation is that various computational parameters may need to be optimized together, such as basis parameters and collocation point ranges and distributions (which depend on the basis [88]). An AI-assisted implementation makes this easy, just as it makes easy changing the coordinates in which the Schrödinger equation is solved (on which basis functions depend) and the type of basis functions. To facilitate such calculations, we developed a Claude Skill for applying the method described in section 2. These results suggest that rectangular collocation merits further study for nuclear few-body problems.

# 5 Acknowledgements

This work is supported by the National Natural Science Foundation of China under No. 12405134. X.H.W. acknowledges funding from the China Scholarship Council (File No. 202506650039). S. M. thanks Prof. Tucker Carrington of Queen’s University for discussions.

# 6 Data availability

The Claude Skill, codes and data are available as on https://github.com/sergeimanzhos/nuclear-rectangular-collocation .

# 7 Conflicts of interest

The authors have no conflicts of interest

# 8 Author contributions

Sergei Manzhos: conceptualization, methodology, investigation, software, formal analysis, resources, writing – original draft, writing – review and editing.

Xin-Hui Wu: conceptualization, investigation, writing – review and editing.